\documentclass[aps,prl,reprint,superscriptaddress,amsmath,amssymb,floatfix,longbibliography]{revtex4-2}
\usepackage[T1]{fontenc}
\usepackage[utf8]{inputenc}
\usepackage{newtxtext,newtxmath}   % Times family, text and math
\usepackage{bm}
\usepackage{dcolumn}
\usepackage[colorlinks=true,linkcolor=blue!50!black,citecolor=blue!50!black,urlcolor=blue!50!black]{hyperref}
\usepackage[normalem]{ulem} %for \sout
\usepackage{fancyhdr}
\newcommand{\ms}{m}                         % mass of the spin-2 field
\newcommand{\Oone}{(\mathcal{O}_1)}         % first symmetry operator (linear in k); used with indices
\newcommand{\Otwo}{(\mathcal{O}_2)}         % second symmetry operator (quadratic in k); used with indices
\newcommand{\cE}{\mathcal{E}}               % field operator
\newcommand{\cK}{\mathcal{K}}               % function omega x^2 - q
\newcommand{\cR}{\mathcal{R}}               % radial function
\newcommand{\cS}{\mathcal{S}}               % angular function
\newcommand{\cM}{\mathcal{M}}
\newcommand{\fD}{\mathfrak{D}}
\newcommand{\dd}{\mathrm{d}}
\newcommand{\appeq}[1]{\setcounter{equation}{0}\renewcommand{\theequation}{#1\arabic{equation}}\renewcommand{\theHequation}{#1\arabic{equation}}}

\begin{document}

\title{Direct separation of spin-2 fields in Kerr-NUT-(A)dS spacetimes}

\author{Finnian Gray}
%\email{finnian.gray@mq.edu.au}
\affiliation{School of Mathematical and Physical Sciences, Macquarie University, NSW 2109, Australia}
\author{Viktor Skoup\'y}
\affiliation{Institute of Theoretical Physics, Faculty of Mathematics and Physics, Charles University, V Hole\v{s}ovi\v{c}k\'ach 2, 180 00 Prague 8, Czech Republic}
\author{Vojt\v{e}ch Witzany}
\affiliation{Institute of Theoretical Physics, Faculty of Mathematics and Physics, Charles University, V Hole\v{s}ovi\v{c}k\'ach 2, 180 00 Prague 8, Czech Republic}

\date{\today}

\begin{abstract}
We separate the equations of massless and massive spin-2 fields on Kerr-NUT-(A)dS spacetimes directly for the metric or tensor perturbation in the traceless Lorenz gauge. 
The joint eigenvalue problem of the Killing and hidden-symmetry operators reduces the perturbation to a vector dressed by the principal tensor, and, in a second step, the vector to a scalar obeying decoupled radial and angular ordinary differential equations. 
An algebraic spectral curve that follows from the field equations, independent of the black-hole mass and NUT parameters, relates the separation constants and provides labels for the polarizations.
\end{abstract}

\maketitle
\thispagestyle{fancy}

\textit{Introduction}---Much of what we know about rotating black holes rests on a hidden symmetry. 
Carter found that geodesic motion and scalar waves separate in the Kerr-NUT-(A)dS family of spacetimes~\cite{Carter:1968ks,Carter:1968rr}, which adds a Newman--Unti--Tamburino (NUT) parameter and a cosmological constant, hence (anti-)de Sitter [(A)dS] asymptotics, to the Kerr black hole, and Teukolsky showed that curvature components of gravitational perturbations of Kerr decouple and separate~\cite{Teukolsky:1972my,Teukolsky:1973ha}. 
Quasinormal-mode spectroscopy and waveform models of extreme-mass-ratio inspirals are built on these equations~\cite{Barack:2018yvs,Pound:2021qin,LISA:2024hlh}. 
Yet the Teukolsky scalars are not the metric. 
The perturbation $h_{\mu\nu}$ itself must be reconstructed through Hertz potentials in radiation gauges~\cite{Chrzanowski:1975wv,Kegeles:1979an,Wald:1978vm}, which develop singularities in the presence of sources~\cite{Pound:2013faa} and have to be corrected~\cite{Green:2019nam,Toomani:2021jlo} or transformed to the Lorenz gauge used in second-order self-force calculations~\cite{Pound:2019lzj,Warburton:2021kwk,Dolan:2021ijg,Dolan:2023enf,Wardell:2024yoi,Leather:2026gnc}. 
For a \emph{massive} spin-2 field, be it a massive graviton, a Kaluza--Klein mode or an ultralight dark-matter candidate~\cite{Fierz:1939ix,Hinterbichler:2011tt,deRham:2014zqa,Hassan:2011zd,Marzola:2017lbt}, the situation is worse: a counterpart of the Teukolsky equation was found only very recently~\cite{Dias:2026zri}, and the instabilities such a field triggers on black holes~\cite{Babichev:2013una,Brito:2013wya,Brito:2020lup} were until then accessible only through slow-rotation expansions or partial differential equations~\cite{Dias:2023ynv,East:2023nsk}.

The separability of all these problems traces back to one object, the so-called principal tensor $k_{\mu\nu}$~\cite{Walker:1970un,Kubiznak:2006kt,Frolov:2017kze}. However, this connection was obscured through the use of curvature and Maxwell invariants, although the equivalent Killing spinor has played an important role~\cite{Andersson:2015xla}.
Consequently, vector fields long resisted a direct separation, until Lunin~\cite{Lunin:2017drx} and Frolov, Krtou\v{s}, and Kubiz\v{n}\'ak~\cite{Frolov:2018pys,Krtous:2018bvk} discovered that the Maxwell and Proca equations separate for a potential $A_\mu$ of the form
\begin{equation}\label{eq:lfkk}
P_\mu{}^\nu A_\nu=Z_{,\mu},\qquad P_{\mu\nu}\equiv g_{\mu\nu}+i\beta\,k_{\mu\nu},
\end{equation}
with $Z$ a separable scalar and $\beta$ a separation constant. 
This Ansatz made precise spectra and gravitational-wave signatures of vector-boson clouds computable~\cite{Frolov:2018ezx,Dolan:2018dqv,Siemonsen:2019ebd,Baumann:2019eav}.

For spin 2 the generalization of this Ansatz was not known until now. 
Gray and Kubiz\v{n}\'ak~\cite{Gray:2024kad} constructed operators, built from $k_{\mu\nu}$, that commute with the linearized Einstein operator, but left open whether they suffice ``to directly separate gravitational perturbations.'' 
Dias and Santos~\cite{Dias:2026zri} recently separated the massive field on Kerr in a mixed set of curvature and metric variables; the radial problem becomes a single equation, but the angular problem remains a coupled system of five, and the massless limit is singular. Mei~\cite{Mei:2023pho,Mei:2026oem} separated the vacuum equations on Kerr component by component with computer algebra, and matrix-valued separations were found for related backgrounds~\cite{Hintz:2026jiw,Yoshida:2026yly,Zhao:2026gen,Gray:2026rzu,Santos:2026pbu,Zhao:2026kcs,Furugori:2026pjx}. 
The tension is plain. 
Commuting operators exist, but for a tensor field their joint eigenvalue problem is a coupled system for ten components, with no reason to factorize; and in the massless case the operator linear in $k_{\mu\nu}$ degenerates into a Killing symmetry.

In this Letter we resolve the tension by solving the joint eigenvalue problem for spin-2 fields using the LFKK polarization tensor. 
We find that the field $h_{\mu\nu}$ can be written in terms of a transverse vector field $V_\mu{}^{;\mu}=0$ which, in turn, can be reduced to a single scalar field $Z$:
\begin{align}
    P_{(\mu}{}^{\kappa}h_{\nu)\kappa}&=V_{\mu;\nu}+V_{\nu;\mu} \,, \label{eq:vector}\\
    \big(P_\mu{}^\kappa P_\kappa{}^\nu+\varepsilon\,\delta_\mu{}^\nu\big)V_\nu&=P_\mu{}^\nu Z_{,\nu}+i\beta\,Z\,\xi_\mu \,. \label{eq:scalar}
\end{align}
Here $\varepsilon$ is another separation constant. %\fg{Add ref to sep eqs.} 
Fortuitously, the field equations for $Z$ can then be recast as a pair of decoupled second-order ordinary differential equations (ODEs) for all polarizations, any field mass, and the entire Kerr-NUT-(A)dS family in all dimensions~%
\footnote{The details are involved and we present them in a companion paper~\cite{PrepHigherD}.}%
\nocite{PrepHigherD}
.
We use $G=c=1$, the signature $({-}{+}{+}{+})$, commas for partial and semicolons for covariant derivatives, and $T_{(\mu\nu)} \equiv \tfrac12(T_{\mu\nu} + T_{\nu\mu})$.

\textit{Spacetime and hidden symmetry}---In Carter coordinates $x^\mu=(\tau,r,y,\psi)$ the Kerr-NUT-(A)dS metric reads~\cite{Carter:1968ks,Frolov:2017kze}
\begin{align}\label{eq:metric}
\dd s^2={}&-\frac{\Delta_r}{\Sigma}\big(\dd\tau+y^2\dd\psi\big)^2+\frac{\Delta_y}{\Sigma}\big(\dd\tau-r^2\dd\psi\big)^2\nonumber\\
&+\frac{\Sigma}{\Delta_r}\,\dd r^2+\frac{\Sigma}{\Delta_y}\,\dd y^2 ,
\end{align}
with $\Sigma=r^2+y^2$, $\Delta_r=\Delta(r;M)$, and $\Delta_y=\Delta(-iy;-iN)$, where
\begin{equation}\label{eq:Delta}
\Delta(x;\cM)\equiv a^2-2\cM x+\Xi x^2-\tfrac13\Lambda x^4 .
\end{equation}
The metric satisfies $R_{\mu\nu}=\Lambda g_{\mu\nu}$; $M$ is the mass, $N$ the NUT parameter, and $a$, $\Xi$ are free constants. 
For Kerr-(A)dS black holes $N=0$, $a$ is the rotation parameter, $\Xi=1-\tfrac13\Lambda a^2$, and $y=a\cos\theta$; for Kerr ($\Lambda=0$) the Boyer--Lindquist time and azimuthal angle are $t=\tau+a^2\psi$ and $\varphi=a\psi$ (at general parameter values see Ref.~\cite{Kolar:2019gzy}).
The radial and the angular sectors thus enter on the same footing, and the substitution $r\to-iy$, $M\to-iN$ maps one to the other. 
The spacetime admits the principal tensor, a two-form $k_{\mu\nu}=B_{\nu,\mu}-B_{\mu,\nu}$ with $B_\mu\dd x^\mu=-\tfrac12[(r^2-y^2)\dd\tau+r^2y^2\dd\psi]$, which obeys
\begin{equation}\label{eq:ccky}
k_{\mu\nu;\kappa}=g_{\kappa\mu}\xi_\nu-g_{\kappa\nu}\xi_\mu,\qquad \xi^\mu=\tfrac13k^{\nu\mu}{}_{;\nu} .
\end{equation}
Mathematically, this object is a closed conformal Killing--Yano (CCKY) two-form~\cite{Frolov:2017kze}. 
All symmetries descend from it: $\xi^\mu=(1,0,0,0)$ is the primary Killing vector, $K_{\mu\nu}=k_{\mu\kappa}k_\nu{}^\kappa-\tfrac12g_{\mu\nu}k_{\kappa\rho}k^{\kappa\rho}$ is the Killing tensor, and $\eta^\mu=-K^\mu{}_\nu\xi^\nu=(0,0,0,1)$ is the secondary Killing vector. 
As a linear map $k_\mu{}^\nu$ has four null eigenvectors, the (unnormalized) principal tetrad $e_A{}^\mu$ with $A=1,\dots,4$,
\begin{equation}\label{eq:tetrad}
\begin{aligned}
e_{1}{}^\mu,\,e_2{}^\mu&=\big(r^2/\Delta_r,\,\pm1,\,0,\,1/\Delta_r\big),\\
e_{3}{}^\mu,\,e_4{}^\mu&=\big({-y^2}/\Delta_y,\,0,\,\pm i,\,1/\Delta_y\big),
\end{aligned}
\end{equation}
with $e_A{}^\mu k_\mu{}^\nu=x_A\,e_A{}^\nu$ and eigenvalues $x_A=(r,-r,-iy,iy)$. 
Capital Latin letters label tetrad vectors and are never summed over unless a sum is written; components are denoted $V_A=e_A{}^\mu V_\mu$ and $h_{AB}=e_A{}^\mu e_B{}^\nu h_{\mu\nu}$, and we call $h_{AA}$ the tetrad-diagonal components. 
The tetrad vectors form two conjugate pairs; $\bar A$ denotes the partner of $A$, so that $x_{\bar A}=-x_A$, and explicitly this maps  $e_1\leftrightarrow e_2, e_3\leftrightarrow e_4$.
The existence of a CCKY two-form with nondegenerate eigenvalues suffices to determine the Kerr-NUT-(A)dS class of spacetimes uniquely, in all dimensions~\cite{Houri:2007xz,Krtous:2008tb,Mason:2010zzc}.

\textit{Modes}---The Killing symmetries are diagonalized as usual. Throughout, the components of all fields are functions of $r$ and $y$ times $e^{-i\omega\tau+iq\psi}$; in Kerr the azimuthal number is $q/a+a\omega$. 
On such a mode function $\Psi$ each tetrad vector differentiates in one variable only,
\begin{equation}\label{eq:Da}
D_A\Psi\equiv e_A{}^\mu\Psi_{,\mu}=\frac{\partial\Psi}{\partial x_A}-\frac{i\,\cK(x_A)}{\Delta_A}\,\Psi ,
\end{equation}
where $\cK(x)=\omega x^2-q$, $\Delta_1=\Delta_2=\Delta_r$, $\Delta_3=\Delta_4=\Delta_y$, and $\partial/\partial x_A$ denotes $\partial/\partial r$, $-\partial/\partial r$, $i\,\partial/\partial y$, and $-i\,\partial/\partial y$ for $A=1,2,3,4$. 
The tetrad vectors are tangents of affinely parametrized geodesics, so that $e_A{}^\mu e_A{}^\nu X_{\mu;\nu}=D_AX_A$ for every vector $X_\mu$.

\textit{Spin-2 fields and their symmetry operators}---A spin-2 field of mass $\ms$ on the background~\eqref{eq:metric} obeys the Fierz--Pauli equations~\cite{Fierz:1939ix}, which for $\ms^2\neq0,\tfrac23\Lambda$ are equivalent to
\begin{equation}\label{eq:FP}
h_{\mu\nu;\kappa}{}^{\kappa}+2R_{\mu\kappa\nu\rho}h^{\kappa\rho}=\ms^2h_{\mu\nu},\quad
h_{\mu\nu}{}^{;\nu}=0,\quad h^\mu{}_\mu=0 .
\end{equation}
For $\ms=0$ these are the linearized Einstein equations in the traceless Lorenz gauge, which leaves the residual freedom $h_{\mu\nu}\to h_{\mu\nu}+\zeta_{\mu;\nu}+\zeta_{\nu;\mu}$ with $\zeta^\mu{}_{;\mu}=0$ and $\zeta_{\mu;\nu}{}^{\nu}+\Lambda\zeta_\mu=0$.

Gray and Kubiz\v{n}\'ak~\cite{Gray:2024kad} found four new linear differential operators built from $k_{\mu\nu}$ that map solutions of Eq.~\eqref{eq:FP} to solutions and commute with each other and with the Lie derivatives along $\xi^\mu$ and $\eta^\mu$. 
Two of them are nontrivial in the traceless Lorenz gauge; we write their action on $h_{\mu\nu}$ as $\Oone_{\mu\nu}{}^{\kappa\rho}h_{\kappa\rho}$ for the operator linear in $k_{\mu\nu}$ and $\Otwo_{\mu\nu}{}^{\kappa\rho}h_{\kappa\rho}$ for the one quadratic in $k_{\mu\nu}$%
~\footnote{In Ref.~\cite{Gray:2024kad} they are denoted $\mathcal{O}^{(t)}_{\ell_1}$ and $\mathcal{O}^{(t)}_{q_3}$. For $\ms\neq0$ on Kerr they are equivalent to the operators of Ref.~\cite{Dias:2026zri}; in particular, the eigenvalue equation of the first-order operator of that reference can be rearranged into Eq.~\eqref{eq:vector}.}. 
The covariant expression of the second is lengthy, but on solutions of Eq.~\eqref{eq:FP} the content of both is transparent in the principal tetrad. 
Let $U_\mu[h]\equiv-\tfrac12k^{\nu\kappa}h_{\kappa\mu;\nu}-\xi^\nu h_{\mu\nu}$ be the ``twisted divergence'' of $h_{\mu\nu}$. 
On a mode solution the first operator has the components
\begin{align}\label{eq:O1}
e_A{}^\mu e_B{}^\nu\Oone_{\mu\nu}{}^{\kappa\rho}h_{\kappa\rho}={}&\big[i\omega+\tfrac12\ms^2(x_A+x_B)\big]h_{AB}\nonumber\\
&+e_A{}^\mu e_B{}^\nu(U_{\mu;\nu}+U_{\nu;\mu}) .
\end{align}
In other words, $\mathcal{O}_1$ acts as a Killing derivative, plus the principal tensor acting on each index, plus a gauge transformation [Eq.~\eqref{eq:identity}]. 
The second operator is of Carter type, with principal part $-(K^{\kappa\rho}h_{\mu\nu;\rho})_{;\kappa}$~\cite{Gray:2024kad}. 
On solutions its tetrad-diagonal components simplify considerably~\cite{SM},
\begin{equation}\label{eq:O2}
e_A{}^\mu e_A{}^\nu\Otwo_{\mu\nu}{}^{\kappa\rho}h_{\kappa\rho}=\fD_Ah_{AA}+8U_A ,
\end{equation}
with an operator in the variable $x_A$ alone,
\begin{equation}\label{eq:frakD}
\fD_Ah_{AA}\equiv\big[2\Xi+6i\omega x_A-(\ms^2+2\Lambda)x_A^2\big]h_{AA}+2D_AC_A ,
\end{equation}
where $C_A\equiv-(2\Delta_A)^{-1}D_{\bar A}(\Delta_A^2h_{AA})$.
For $\ms=0$ and $U_\mu=0$ the eigenvalue equation of $\fD_A$ is the Teukolsky equation~\cite{Teukolsky:1973ha} in $x_A$.

\textit{The joint eigenvalue problem}---Counting the two Killing symmetries, there are four mutually commuting operators that preserve the space of solutions of Eq.~\eqref{eq:FP} in four dimensions. 
We therefore seek solutions that are their joint eigentensors:
\begin{equation}\label{eq:joint}
\begin{aligned}
\Oone_{\mu\nu}{}^{\kappa\rho}h_{\kappa\rho}&=i\big(\omega+\ms^2/\beta\big)h_{\mu\nu},\\
\Otwo_{\mu\nu}{}^{\kappa\rho}h_{\kappa\rho}&=\lambda\,h_{\mu\nu} ,
\end{aligned}
\end{equation}
where the constants $\beta$ and $\lambda$ parametrize the eigenvalues. For a scalar field such a problem is solved by a product of functions of one variable. 
For a tensor field Eqs.~\eqref{eq:FP} and~\eqref{eq:joint} are coupled partial differential equations for the ten independent components of $h_{\mu\nu}$, and the nontrivial problem is to decouple and separate them.

\textit{Vector Ansatz}---In the tetrad the first of Eqs.~\eqref{eq:joint} is algebraic in $h_{AB}$ and $U_{(\mu;\nu)}$: by Eq.~\eqref{eq:O1} it reads $(i\ms^2/2\beta)(p_A+p_B)h_{AB}=e_A{}^\mu e_B{}^\nu(U_{\mu;\nu}+U_{\nu;\mu})$ with $p_A\equiv1+i\beta x_A$. 
In terms of $V_\mu\equiv-(i\beta/\ms^2)U_\mu$,
\begin{equation}\label{eq:hab}
h_{AB}=\frac{2\,e_A{}^\mu e_B{}^\nu\,(V_{\mu;\nu}+V_{\nu;\mu})}{p_A+p_B} ,
\end{equation}
so that ten unknown components are traded for four components of $V_\mu$ (the denominator equals $2$ for the components $12$ and $34$, and $h_{AA}$ stays regular where $p_A$ vanishes, see Appendix~A). 
The $p_A$ are the eigenvalues of the tensor $P_\mu{}^\nu$ of Eq.~\eqref{eq:lfkk}, $e_A{}^\mu P_\mu{}^\nu=p_A\,e_A{}^\nu$, and Eq.~\eqref{eq:hab} is the tetrad form of Eq.~\eqref{eq:vector}. 
This is the announced statement: twisted by the principal tensor, the field is a pure-gauge field, now generated by a vector. 
The mass has dropped out of Eq.~\eqref{eq:vector}, and the trace of the equation gives $V^\mu{}_{;\mu}=0$. 
We may now turn the logic around and regard $V_\mu$ as the unknown. 
A field built from a divergence-free $V_\mu$ by Eq.~\eqref{eq:hab} is traceless and, by Eq.~\eqref{eq:twistE}, solves Eqs.~\eqref{eq:FP} if and only if it is transverse and $i\beta\,U_\mu+\ms^2V_\mu=0$.

\textit{Scalar Ansatz}---The ``tetrad-diagonal'' components carry the rest of the argument. 
For them Eq.~\eqref{eq:hab} and, by Eq.~\eqref{eq:O2}, the second of Eqs.~\eqref{eq:joint} read
\begin{equation}\label{eq:pair}
p_A\,h_{AA}=2D_AV_A ,\qquad (\fD_A-\lambda)\,h_{AA}=-\frac{8i\ms^2}{\beta}\,V_A .
\end{equation}
For each $A$ these are ordinary differential equations in $x_A$, and nothing in them relates the four directions.  
The link is transversality, which expresses $C_A$ inside $\fD_A$ through $V_A$ and the gradient of one scalar, common to all four directions. 
In Appendix~B we show that $h_{\mu\nu}{}^{;\nu}=0$ implies the following equation 
for a 
field of the form~\eqref{eq:hab} with $i\beta\,U_\mu=-\ms^2V_\mu$ [Eq.~\eqref{eq:kin}],
\begin{align}\label{eq:trans}
\beta^2C_A={}&2\big[2\ms^2-3\omega\beta+i\beta(\ms^2-2\Lambda)x_A\big]V_A\nonumber\\
&-(3\ms^2-2\Lambda)\,D_AZ ,
\end{align}
where 
\begin{equation}\label{eq:Zdef}
(3\ms^2-2\Lambda)Z\equiv2i\beta\big(\xi^\mu V_\mu+k^{\mu\nu}V_{\nu;\mu}\big)-\tfrac12\beta^2K^{\mu\nu}h_{\mu\nu} .
\end{equation}
This is the origin of the scalar potential.
Now insert Eq.~\eqref{eq:trans} into the second of Eqs.~\eqref{eq:pair}, with $\fD_A$ of Eq.~\eqref{eq:frakD}, and eliminate $D_AV_A$ with the first. If the eigenvalue is parametrized by a constant $\varepsilon$ as
\begin{equation}\label{eq:Q}
\lambda=2\Xi-\frac{6\omega}{\beta}+\frac{4\ms^2-(3\ms^2-2\Lambda)(1+\varepsilon)}{\beta^2} ,
\end{equation}
every term of the second of Eqs.~\eqref{eq:pair} acquires the factor $3\ms^2-2\Lambda$, and for $3\ms^2\neq2\Lambda$ the equation becomes
\begin{equation}\label{eq:hess}
2D_AD_AZ=(p_A^2+\varepsilon)\,h_{AA}+4i\beta\,V_A .
\end{equation}
Multiplying Eq.~\eqref{eq:hess} by $p_A$ and using $e_A{}^\mu p_{A,\mu}=i\beta$ and the first of Eqs.~\eqref{eq:pair} once more, we find
\begin{equation}\label{eq:first}
D_A\big[(p_A^2+\varepsilon)V_A-p_AD_AZ+i\beta Z\big]=0 .
\end{equation}
The brackets themselves vanish, being the components of a conformal Killing vector [Eqs.~\eqref{eq:double}--\eqref{eq:idH}], so that
\begin{equation}\label{eq:Va}
V_A=\frac{p_A\,D_AZ-i\beta\,Z}{p_A^2+\varepsilon}=\frac{p_A^2}{p_A^2+\varepsilon}\,D_A\Big(\frac{Z}{p_A}\Big).
\end{equation}
This is the scalar Ansatz: the four components of the vector descend from one scalar. 
Since $\xi_\mu e_A{}^\mu=-1$, its covariant form is the announced Eq.~\eqref{eq:scalar}. 
For cases where $3\ms^2=2\Lambda$, Eqs.~\eqref{eq:Zdef} and~\eqref{eq:Q} do not define $Z$ and $\varepsilon$, and the scalar drops out of Eq.~\eqref{eq:trans}; Eqs.~\eqref{eq:hess} and~\eqref{eq:Va} then hold for the modes constructed below, with $\varepsilon$ a root of the curve~\eqref{eq:curve}, by continuity in the parameters.

\textit{Separation}---Two scalar equations remain to be imposed on $Z$, and both are of manifestly separable form, because $V_A$ is obtained from $Z$ by an operator in $x_A$ only. 
The first is $V^\mu{}_{;\mu}=0$, the trace of Eq.~\eqref{eq:vector}; since $\sqrt{-\det g_{\mu\nu}}=\Sigma$,
\begin{align}\label{eq:div}
2\Sigma\,V^\mu{}_{;\mu}={}&-D_2(\Delta_rV_1)-D_1(\Delta_rV_2)\nonumber\\
&+D_4(\Delta_yV_3)+D_3(\Delta_yV_4)=0 .
\end{align}
The second comes from the requirement that the trace of the $\mathcal{O}_2$ eigenvalue equation also has to be zero, which yields [see Eq.~\eqref{eq:double}]
\begin{equation}\label{eq:wave}
Z_{;\mu}{}^{\mu}+(2\Lambda-\ms^2)Z=4i\beta\,\xi^\mu V_\mu .
\end{equation}
Here $2\Sigma\,Z_{;\mu}{}^{\mu}$ is given by Eq.~\eqref{eq:div} with $D_AZ$ in place of $V_A$, and $2\Sigma\,\xi^\mu V_\mu=\Delta_r(V_1+V_2)-\Delta_y(V_3+V_4)$. 
For $Z=\cR(r)\,\cS(y)\,e^{-i\omega\tau+iq\psi}$ each equation splits into a radial and an angular one with a separation constant, $\kappa$ for Eq.~\eqref{eq:div} and $\gamma$ for Eq.~\eqref{eq:wave}. 
All four are instances of two ODEs that can be expressed in the general form
\begin{align}
&D_-\left(\Delta\,\mathcal{V}_+ f \right)
+D_+\left(\Delta\,\mathcal{V}_- f \right)=\kappa f ,\label{eq:master}\\
\begin{split}
& D_-(\Delta D_+f)+D_+(\Delta D_-f)+4i\beta\,\Delta\,(\mathcal{V}_++\mathcal{V}_-)f \\
&\quad \quad \quad {}+2(\ms^2-2\Lambda)\,x^2f=\gamma f ,\label{eq:second}
\end{split}
\\
&\,\mathcal{V}_\pm f \equiv \frac{\,p_\pm^2}{p_\pm^2+\varepsilon}\,D_\pm\Big(\frac{f}{p_\pm}\Big) \nonumber
\end{align}
with $p_\pm=1\pm i\beta x$, $D_\pm=\pm\,\dd/\dd x-i\cK(x)/\Delta$, $\Delta=\Delta(x;\cM)$, and the operator $\mathcal{V}_\pm$ can be used to generate $V_A$. 
Here $x$ stands for $r$ or $-iy$: the radial function is $\cR(r)=f(r)$ with $\cM=M$, for which $D_\pm$ and $p_\pm$ are $D_1$, $D_2$ and $p_1$, $p_2$; the angular one is $\cS(y)=f(-iy)$ with $\cM=-iN$, for which they are $D_3$, $D_4$ and $p_3$, $p_4$. 
Covariantly, Eq.~\eqref{eq:master} is the Carter-type equation $2(K^{\mu\nu}V_\nu)_{;\mu}=\kappa Z$.

Equations~\eqref{eq:master} and~\eqref{eq:second} are independent and, consequently, have no common solution at generic values of the separation constants. However, one can find a relation between the constants $\kappa$, $\gamma$, $\beta$, and $\varepsilon$ that makes the equations equivalent. Let $\mathfrak{M}f$ and $\mathfrak{N}f$ denote the left-hand sides of Eqs.~\eqref{eq:master} and~\eqref{eq:second}. 
Their leading coefficients differ by the factor $\chi\equiv(p_+p_-+\varepsilon)/[(p_+^2+\varepsilon)(p_-^2+\varepsilon)]$, and in $(\mathfrak{M}-\kappa)f-\chi\,(\mathfrak{N}-\gamma)f$ all derivatives of $f$ cancel identically, leaving $f$ times an even quartic polynomial $c_0+c_2x^2+c_4x^4$ over $(p_+^2+\varepsilon)(p_-^2+\varepsilon)$ [Eq.~\eqref{eq:compat}]. 
A common solution thus exists only if the polynomial vanishes identically. Its coefficients $c_4$ and $c_2$ vanish if and only if
\begin{equation}\label{eq:consts}
\kappa=\frac{2}{\beta^2}\big(2\omega\beta-\ms^2\big),\qquad \gamma=-2\lambda ,
\end{equation}
with $\lambda$ of Eq.~\eqref{eq:Q}: the separation constant of the wave equation is $-2$ times the eigenvalue of the second operator. 
Then $c_0$ vanishes if and only if $(\beta,\varepsilon)$ lies on the \emph{spectral curve}
\begin{align}\label{eq:curve}
\beta\big[\omega(\varepsilon+1)(\varepsilon-2)&-q\beta^2(\varepsilon+2)+\beta\,\Xi\,(\varepsilon+1)+a^2\beta^3\big]\nonumber\\
&=(\varepsilon+1)\big[2\ms^2\varepsilon-\Lambda(\varepsilon+1)\big].
\end{align}
The two equations are then proportional, and we find the conditions also sufficient: with them transversality and $i\beta\,U_\mu+\ms^2V_\mu=0$ hold, and the mode solves Eqs.~\eqref{eq:FP} and~\eqref{eq:joint}. 
The curve contains neither $M$ nor $N$, so the radial and the angular equation share the same constants.
It ties $\varepsilon$ to $\beta$: the eigenvalues of the two hidden-symmetry operators cannot be chosen independently, and for fixed $\beta$, Eq.~\eqref{eq:curve} is quadratic in $\varepsilon$.
We analyzed the singularities of Eqs.~\eqref{eq:master} and~\eqref{eq:second} by the Frobenius method. We found that, apart from $x=\infty$, Eq.~\eqref{eq:master} has three sets of singular points, all regular. The roots of $\Delta$ are singular points with the same exponents as for the scalar wave equation while all other regular singular points are only apparent on the spectral curve (see Appendix~C and Supplemental Material \cite{SM}).

Equations~\eqref{eq:hab},~\eqref{eq:Va},~\eqref{eq:master},~\eqref{eq:consts}, and~\eqref{eq:curve} comprise our main result. 
A local solution is constructed as follows: choose $(\omega,q)$ and a pair $(\beta,\varepsilon)$ on the curve~\eqref{eq:curve}; solve Eq.~\eqref{eq:master} for $\cR$ and $\cS$; differentiate once to obtain $V_A$ from Eq.~\eqref{eq:Va}, and once more to obtain $h_{AB}$ from Eq.~\eqref{eq:hab}, whose numerator is given in Eqs.~\eqref{eq:Laa}--\eqref{eq:L34}. 
The mass enters only through $\kappa$ and the right-hand side of Eq.~\eqref{eq:curve}, the cosmological constant in addition through $\Delta$ and, for Kerr-(A)dS, through $\Xi$. 

\textit{Polarizations and completeness}---Locally the eigenvalues are not discrete: Eq.~\eqref{eq:master} has solutions for any point on the spectral curve. 
To count them, fix the eigenvalues $(\omega,q,\lambda)$ of the three operators that survive for a scalar field. 
Eliminating $\varepsilon$ between Eqs.~\eqref{eq:curve} and~\eqref{eq:Q} leaves a quintic for $1/\beta$, and each root carries two radial times two angular solutions. 
This gives $5\times2\times2=20$ modes, which is the dimension of the space of solutions of Eq.~\eqref{eq:FP} with these $(\omega,q,\lambda)$: the Ans\"atze capture every local joint eigentensor, and the five roots are the five polarizations of a massive spin-2 field.
Globally, regularity of $\cS(y)$ at the two adjacent roots of $\Delta_y$ that represent the axis, where the exponents of Eq.~\eqref{eq:second} are $\pm i\cK/(\dd\Delta/\dd x)$ as for a scalar field, turns Eq.~\eqref{eq:second} with $x=-i y$ into a nonlinear eigenvalue problem \footnote{It is unclear to us which boundary condition to apply in the case of nonzero NUT charge at the NUT string singularity, but if a boundary condition is chosen, then the statement holds also in this case.}. 
Its eigenvalue is $-2\lambda$, with $\varepsilon(\omega,q,\lambda),\beta(\omega,q,\lambda)$ supplied by a branch of the spectral curve; $\lambda$ thus plays the role of the angular separation constant (c.f.~\cite{Frolov:2018ezx} for the analogous statement about the spin 1 LFKK ansatz). Consequently, for each $(\omega,q)$ it takes a discrete set of values $\lambda_j$, which we find to be real for real $\omega$. 

For Schwarzschild-(A)dS ($N=a=0$) the curve factorizes and regularity becomes algebraic [Eqs.~\eqref{eq:even} and~\eqref{eq:odd}].
For each multipole $\ell\geq2$ there are then three even-parity and two odd-parity eigenvalues, two plus one for $\ell=1$, and one for $\ell=0$. 
These are the multiplets of helicities $0,\pm1,\pm2$, and they match the number of radial degrees of freedom of the Fierz--Pauli field in each harmonic sector of the Schwarzschild spacetime~\cite{Brito:2013wya}, where the modes are therefore complete. 
For Kerr-(A)dS these multiplets continue numerically to a real regular eigenvalue~\cite{SM}.
We regard this as strong evidence for completeness; a proof is open. 
Frequencies of quasinormal modes and bound states then follow from the radial equation with the usual conditions at the horizon and at infinity.

\textit{Orthogonality}---For two solutions $h_{\mu\nu}$ and $\tilde h_{\mu\nu}$ of Eq.~\eqref{eq:FP} the symplectic current $J^\kappa=\tilde h^{\mu\nu}h_{\mu\nu}{}^{;\kappa}-h^{\mu\nu}\tilde h_{\mu\nu}{}^{;\kappa}$ is conserved~\cite{Iyer:1994ys,Green:2022htq}.
For modes with opposite $(\omega,q)$ its flux through a surface of constant $r$, $\Phi[\tilde h_{\mu\nu},h_{\mu\nu}]\equiv\int J^\kappa r_{,\kappa}\,\Sigma\,\dd y$, is independent of $r$ and defines an antisymmetric product. The first symmetry operator is antisymmetric in this product,
\begin{equation}\label{eq:antisym}
\Phi\big[\tilde h_{\mu\nu},\Oone_{\mu\nu}{}^{\kappa\rho}h_{\kappa\rho}\big]=-\Phi\big[\Oone_{\mu\nu}{}^{\kappa\rho}\tilde h_{\kappa\rho},h_{\mu\nu}\big],
\end{equation}
as follows from Eq.~\eqref{eq:identity} by integration by parts~\cite{SM}. The curve~\eqref{eq:curve} is invariant under $(\omega,q,\beta)\to-(\omega,q,\beta)$, so each mode $h^{(j)}_{\mu\nu}$ has a partner $\tilde h^{(j)}_{\mu\nu}$ with the same $\varepsilon$, the same $\cR$, $\cS$, and the opposite eigenvalue in Eq.~\eqref{eq:antisym}. 
For $\ms\neq0$ modes $j$ and $j'$ with different eigenvalues are therefore orthogonal, $\Phi[\tilde h^{(j')}_{\mu\nu},h^{(j)}_{\mu\nu}]=0$ for $\beta_{j'}\neq\beta_j$, as in a Sturm--Liouville problem.
The degenerate cases, such as $\ms=0$ below, follow by continuity in $\ms^2$. 
From this, one can derive amplitudes of sourced perturbations by integrating $T^{\mu\nu}\tilde h^{(j)}_{\mu\nu}$ over the source. We will report on the technical details in a companion paper~\cite{PrepSource}.

\textit{Massless limit}---As $\ms\to0$, Eq.~\eqref{eq:O1} shows that the first symmetry operator degenerates into the Killing derivative plus a gauge transformation, and no longer labels anything. 
The Ans\"atze nevertheless survive. 
Three of the five eigenvalues behave as $\beta=O(\ms^2)$; for them $h_{\mu\nu}\to V_{\mu;\nu}+V_{\nu;\mu}$, and the polarizations of helicity $0$ and $\pm1$ decouple as pure gauge. 
The other two stay finite, and for them $U_\mu=(i\ms^2/\beta)V_\mu\to0$: the eigenvalue equation turns into the gauge condition $U_\mu=0$, which we expect to remove the residual freedom of the traceless Lorenz gauge at $\omega\neq0$. 
Equations~\eqref{eq:vector}--\eqref{eq:curve} hold with $\ms=0$. By Eqs.~\eqref{eq:pair} the components $h_{AA}$ then satisfy the Teukolsky equations $(\fD_A-\lambda)h_{AA}=0$, radial for $A=1,2$ and angular for $A=3,4$ [Eq.~\eqref{eq:frakDexp}]. 
For Kerr, $\lambda-2$ is Teukolsky's separation constant~\cite{Teukolsky:1973ha} for spin weight $-2$, which equals $(\ell-1)(\ell+2)$ in Schwarzschild, and for $\beta\to0$ Eq.~\eqref{eq:second} with $\gamma=-2\lambda$ is the Teukolsky equation for spin weight $0$ with separation constant $\lambda$. 
Additionally, since $\Lambda=0$, the constant $\varepsilon$ drops out of Eq.~\eqref{eq:Q}: the second operator now fixes $\beta$, the label that the first operator has lost,
\begin{equation}\label{eq:massless}
\beta=-\frac{6\omega}{\lambda-2},\quad k_{(\mu}{}^{\kappa}h_{\nu)\kappa}=\frac{\lambda-2}{6i\omega}\big(h_{\mu\nu}-V_{\mu;\nu}-V_{\nu;\mu}\big) .
\end{equation}
The two polarizations of helicity $\pm2$ share this $\beta$ and are distinguished by the two roots $\varepsilon$ of Eq.~\eqref{eq:curve}, whose difference turns out to be $3/(\lambda-2)^2$ times the angular Teukolsky--Starobinsky constant $\mathrm{Re}\,C$ of Ref.~\cite{Teukolsky:1974yv}. 
A vacuum perturbation of Kerr with $\omega\neq0$ is determined up to gauge by its Weyl scalars~\cite{Wald:1973wwa}, and the two polarizations generate all of their Teukolsky modes~\cite{SM}; the modes therefore represent a complete physical spectrum. Interestingly, we observe the mode solutions to coincide with the homogeneous traceless Lorenz-gauge modes of \citet{Dolan:2021ijg} and \citet{Mei:2026oem}, even though the route through which they are constructed is vastly different. 

\textit{Discussion}---The hidden symmetry of rotating black holes acts on spin-2 fields in the simplest conceivable way: up to gauge, a mode of the metric perturbation is an \emph{eigentensor of the principal tensor}. Equation~\eqref{eq:massless} thus gives new meaning to a familiar number: Teukolsky's separation constant $\lambda-2$ is, modulo gauge, proportional to the eigenvalue of the map $k_{(\mu}{}^{\kappa}h_{\nu)\kappa}$. 
Equations~\eqref{eq:lfkk},~\eqref{eq:vector}, and~\eqref{eq:hess} form a ladder: one twist turns a vector into a gradient and a tensor into a gauge field, and two twists relate the tensor, along the principal directions, to the Hessian of a scalar. 
This suggests a ``twisted gauge cascade'' might appear also for higher-spin fields. 
Since the identity behind Eq.~\eqref{eq:vector} uses only Eq.~\eqref{eq:ccky} and the Einstein condition, the Ansatz extends to Kerr-NUT-(A)dS spacetimes of any dimension~\cite{Kubiznak:2006kt,Frolov:2017kze}, which we will describe in a companion paper \cite{PrepHigherD}.
The curve~\eqref{eq:curve} does not depend on $M$ and $N$: the relation between the separation constants is the same as for $M=N=0$, that is, for flat or (anti-)de Sitter spacetime in spheroidal coordinates, where Eqs.~\eqref{eq:hab}--\eqref{eq:curve} furnish separable transverse traceless tensor harmonics.

Several applications are within reach. 
The spectra and the gravitational radiation of ultralight spin-2 clouds can now be computed as for vector bosons~\cite{Siemonsen:2019ebd}, with orthogonality providing the perturbation theory of the cloud~\cite{Cannizzaro:2023jle}; the equations extend the reach of the available spectra~\cite{Dias:2023ynv,Dias:2026zri} to Kerr-(A)dS and to NUT charge, and invite a study of the partially massless point $\ms^2=\tfrac23\Lambda$~\cite{Deser:1983mm,Higuchi:1986py,Deser:2001us}, where Eq.~\eqref{eq:Q} ceases to determine $\varepsilon$. 
For vacuum perturbations the modes are Lorenz-gauge metric perturbations in closed form. 
In a companion paper \cite{PrepSource}, we will show that an overlap integral with the source stress energy tensor provides amplitudes for the $\ell\geq 2$, traceless part of the Lorenz-gauge field of the source up to trace and stationary pieces~\cite{Dolan:2023enf,Wardell:2024yoi}. This is the input required by second-order self-force~\cite{Pound:2021qin,Leather:2026gnc} and by quadratic quasinormal modes~\cite{Cheung:2022rbm,Mitman:2022qdl,Green:2022htq}. 
The stationary sector $\omega=0$ and a full proof of completeness with $a \neq0$ are left for future work.

\textit{Acknowledgments}---The work of F.G. is supported by the Schwinger Foundation. V.S. and V.W. were supported by the Czech Science Foundation (GAČR), project No. 26-23696S.  The authors used the AI system Claude (Anthropic) to assist with symbolic computations and with drafting; all results were checked by the authors, who take full responsibility for the content. Verification made use of the \textsc{xAct} package~\cite{xAct} for \textsc{Wolfram Mathematica}~\cite{Mathematica}. This work makes use of the Black Hole Perturbation Toolkit \cite{BHPToolkit}.

\textit{Data availability}---The \textsc{Mathematica} notebook that supports the findings of this Letter is provided in the Supplemental Material~\cite{SM}.

\bibliography{refs}

@article{khanal1983rotating,
  title = {Rotating black hole in asymptotic de Sitter space: Perturbation of the space-time with spin fields},
  author = {Khanal, U.},
  journal = {Phys. Rev. D},
  volume = {28},
  issue = {6},
  pages = {1291--1297},
  numpages = {0},
  year = {1983},
  month = {Sep},
  publisher = {American Physical Society},
  doi = {10.1103/PhysRevD.28.1291},
  url = {https://link.aps.org/doi/10.1103/PhysRevD.28.1291}
}

@article{PrepHigherD,
    author = "Gray, Finnian and Skoupy, Viktor and Witzany, Vojt{\v e}ch",
    title = "{Separation of spin-2 perturbations of higher-dimensional Kerr--NUT-(A)dS black holes}",
    journal = "In preparation",
    year = "2026"
}

@article{PrepSource,
    author = "Gray, Finnian and Skoupý, Viktor and Witzany, Vojt{\v e}ch",
    title = "{Separated sourced metric perturbations of spinning black holes}",
    journal = "In preparation",
    year = "2026"
}

@misc{Dias:2026zri,
    author = "Dias, {\'O}scar J. C. and Santos, Jorge E.",
    title = "{Separation of variables for massive spin-2 fields on the Kerr black hole}",
    eprint = "2610.40780",
    archivePrefix = "arXiv",
    primaryClass = "gr-qc",
    month = "10",
    year = "2026"
}

@article{Kolar:2019gzy,
    author = "Kolar, Ivan and Krtous, Pavel",
    title = "{Symmetry axes of Kerr--NUT-(A)dS spacetimes}",
    eprint = "1905.06585",
    archivePrefix = "arXiv",
    primaryClass = "gr-qc",
    doi = "10.1103/PhysRevD.100.064014",
    journal = "Phys. Rev. D",
    volume = "100",
    number = "6",
    pages = "064014",
    year = "2019"
}

@article{Dias:2023ynv,
    author = "Dias, {\'O}scar J. C. and Lingetti, Giuseppe and Pani, Paolo and Santos, Jorge E.",
    title = "{Black hole superradiant instability for massive spin-2 fields}",
    eprint = "2304.01265",
    archivePrefix = "arXiv",
    primaryClass = "gr-qc",
    doi = "10.1103/PhysRevD.108.L041502",
    journal = "Phys. Rev. D",
    volume = "108",
    number = "4",
    pages = "L041502",
    year = "2023"
}

@article{Houri:2007xz,
    author = "Houri, Tsuyoshi and Oota, Takeshi and Yasui, Yukinori",
    title = "{Closed conformal Killing-Yano tensor and Kerr--NUT-de Sitter spacetime uniqueness}",
    eprint = "0708.1368",
    primaryClass = "hep-th",
    archivePrefix = "arXiv",
    doi = "10.1016/j.physletb.2007.09.034",
    journal = "Physics Letters B",
    volume = "656",
    pages = "214--216",
    year = "2007"
}

@article{Krtous:2008tb,
    author = "Krtous, Pavel and Frolov, Valeri P. and Kubiznak, David",
    title = "{Hidden Symmetries of Higher Dimensional Black Holes and Uniqueness of the Kerr--NUT-(A)dS spacetime}",
    doi = "10.1103/PhysRevD.78.064022",
    journal = "Physical Review D",
    volume = "78",
    pages = "064022",
    year = "2008"
}

@article{Mason:2010zzc,
    author = "Mason, Lionel J. and Taghavi-Chabert, Arman",
    title = "{Killing-Yano tensors and multi-Hermitian structures}",
    eprint = "0805.3756",
    archivePrefix = "arXiv",
    primaryClass = "math.DG",
    doi = "10.1016/j.geomphys.2010.02.008",
    journal = "J. Geom. Phys.",
    volume = "60",
    pages = "907--923",
    year = "2010"
}

@misc{xAct,
  author = {Jos\'{e} M. Mart\'{i}n-Garc\'{i}a},
  title = {{xAct:  Efficient tensor computer algebra for the Wolfram Language}},
  year = 2025,
  url = {https://www.xact.es/},
  urldate = {01/12/2026}
}

@misc{Mathematica,
  author = {{Wolfram Research, Inc.}},
  title  = {Mathematica, {V}ersion 15},
  url    = {https://www.wolfram.com/mathematica},
  year   = 2026,
  note   = {{Champaign, US-IL}, 2026}
}

@article{Brito:2013wya,
    author = "Brito, Richard and Cardoso, Vitor and Pani, Paolo",
    title = "{Massive spin-2 fields on black hole spacetimes: Instability of the Schwarzschild and Kerr solutions and bounds on the graviton mass}",
    eprint = "1304.6725",
    archivePrefix = "arXiv",
    primaryClass = "gr-qc",
    doi = "10.1103/PhysRevD.88.023514",
    journal = "Phys. Rev. D",
    volume = "88",
    number = "2",
    pages = "023514",
    year = "2013"
}

@article{Babichev:2013una,
    author = "Babichev, Eugeny and Fabbri, Alessandro",
    title = "{Instability of black holes in massive gravity}",
    eprint = "1304.5992",
    archivePrefix = "arXiv",
    primaryClass = "gr-qc",
    reportNumber = "LPT-ORSAY-13-34",
    doi = "10.1088/0264-9381/30/15/152001",
    journal = "Class. Quant. Grav.",
    volume = "30",
    pages = "152001",
    year = "2013"
}

@article{Fierz:1939ix,
    author = "Fierz, M. and Pauli, W.",
    title = "{On relativistic wave equations for particles of arbitrary spin in an electromagnetic field}",
    doi = "10.1098/rspa.1939.0140",
    journal = "Proc. Roy. Soc. Lond. A",
    volume = "173",
    pages = "211--232",
    year = "1939"
}

@article{Hinterbichler:2011tt,
    author = "Hinterbichler, Kurt",
    title = "{Theoretical Aspects of Massive Gravity}",
    eprint = "1105.3735",
    archivePrefix = "arXiv",
    primaryClass = "hep-th",
    doi = "10.1103/RevModPhys.84.671",
    journal = "Rev. Mod. Phys.",
    volume = "84",
    pages = "671--710",
    year = "2012"
}

@article{deRham:2014zqa,
    author = "de Rham, Claudia",
    title = "{Massive Gravity}",
    eprint = "1401.4173",
    archivePrefix = "arXiv",
    primaryClass = "hep-th",
    doi = "10.12942/lrr-2014-7",
    journal = "Living Rev. Rel.",
    volume = "17",
    pages = "7",
    year = "2014"
}

@article{Gray:2024kad,
    author = "Gray, Finnian and Kubiz{\v{n}}{\'a}k, David",
    title = "{Homogeneous symmetry operators in Kerr--NUT-AdS spacetimes}",
    eprint = "2401.03553",
    archivePrefix = "arXiv",
    primaryClass = "gr-qc",
    doi = "10.1103/PhysRevD.109.084027",
    journal = "Phys. Rev. D",
    volume = "109",
    number = "8",
    pages = "084027",
    year = "2024"
}

@misc{Gray:2026rzu,
    author = "Gray, Finnian and Ovcharenko, Hryhorii",
    title = "{Separability of coupled gravitational perturbations in Pleba{\'n}ski--Demia{\'n}ski spacetimes}",
    eprint = "2611.18200",
    archivePrefix = "arXiv",
    primaryClass = "gr-qc",
    month = "11",
    year = "2026"
}

@article{Lunin:2017drx,
    author = "Lunin, Oleg",
    title = "{Maxwell{\textquoteright}s equations in the Myers--Perry geometry}",
    eprint = "1708.06766",
    archivePrefix = "arXiv",
    primaryClass = "hep-th",
    doi = "10.1007/JHEP12(2017)138",
    journal = "JHEP",
    volume = "12",
    pages = "138",
    year = "2017"
}

@article{Frolov:2018pys,
    author = "Frolov, Valeri P. and Krtou{\v{s}}, Pavel and Kubiz{\v{n}}{\'a}k, David",
    title = "{Separation of variables in Maxwell equations in Pleba{\'n}ski--Demia{\'n}ski spacetime}",
    eprint = "1802.09491",
    archivePrefix = "arXiv",
    primaryClass = "hep-th",
    doi = "10.1103/PhysRevD.97.101701",
    journal = "Phys. Rev. D",
    volume = "97",
    number = "10",
    pages = "101701",
    year = "2018"
}

@article{Krtous:2018bvk,
    author = "Krtou{\v{s}}, Pavel and Frolov, Valeri P. and Kubiz{\v{n}}{\'a}k, David",
    title = "{Separation of Maxwell equations in Kerr{\textendash}NUT{\textendash}(A)dS spacetimes}",
    eprint = "1803.02485",
    archivePrefix = "arXiv",
    primaryClass = "hep-th",
    doi = "10.1016/j.nuclphysb.2018.06.019",
    journal = "Nucl. Phys. B",
    volume = "934",
    pages = "7--38",
    year = "2018"
}

@article{Frolov:2018ezx,
    author = "Frolov, Valeri P. and Krtou{\v{s}}, Pavel and Kubiz{\v{n}}{\'a}k, David and Santos, Jorge E.",
    title = "{Massive Vector Fields in Rotating Black-Hole Spacetimes: Separability and Quasinormal Modes}",
    eprint = "1804.00030",
    archivePrefix = "arXiv",
    primaryClass = "hep-th",
    doi = "10.1103/PhysRevLett.120.231103",
    journal = "Phys. Rev. Lett.",
    volume = "120",
    pages = "231103",
    year = "2018"
}

@article{Andersson:2015xla,
    author = {Andersson, Lars and B{\"a}ckdahl, Thomas and Blue, Pieter},
    title = "{Spin geometry and conservation laws in the Kerr spacetime}",
    doi = "10.4310/sdg.2015.v20.n1.a8",
    journal = "Surveys in Differential Geometry",
    volume = "20",
    number = "1",
    pages = "183--226",
    year = "2015"
}

@article{Dolan:2018dqv,
    author = "Dolan, Sam R.",
    title = "{Instability of the Proca field on Kerr spacetime}",
    eprint = "1806.01604",
    archivePrefix = "arXiv",
    primaryClass = "gr-qc",
    doi = "10.1103/PhysRevD.98.104006",
    journal = "Phys. Rev. D",
    volume = "98",
    number = "10",
    pages = "104006",
    year = "2018"
}

@article{Dolan:2021ijg,
    author = "Dolan, Sam R. and Kavanagh, Chris and Wardell, Barry",
    title = "{Gravitational Perturbations of Rotating Black Holes in Lorenz Gauge}",
    eprint = "2108.06344",
    archivePrefix = "arXiv",
    primaryClass = "gr-qc",
    doi = "10.1103/PhysRevLett.128.151101",
    journal = "Phys. Rev. Lett.",
    volume = "128",
    number = "15",
    pages = "151101",
    year = "2022"
}

@article{Dolan:2023enf,
    author = "Dolan, Sam R. and Durkan, Leanne and Kavanagh, Chris and Wardell, Barry",
    title = "{Metric perturbations of Kerr spacetime in Lorenz gauge: circular equatorial orbits}",
    eprint = "2306.16459",
    archivePrefix = "arXiv",
    primaryClass = "gr-qc",
    doi = "10.1088/1361-6382/ad52e3",
    journal = "Class. Quant. Grav.",
    volume = "41",
    number = "15",
    pages = "155011",
    year = "2024"
}

@article{Wardell:2024yoi,
    author = "Wardell, Barry and Kavanagh, Chris and Dolan, Sam R.",
    title = "{Sourced metric perturbations of Kerr spacetime in Lorenz gauge}",
    eprint = "2406.12510",
    archivePrefix = "arXiv",
    primaryClass = "gr-qc",
    doi = "10.1088/1361-6382/ae0918",
    journal = "Class. Quant. Grav.",
    volume = "42",
    number = "20",
    pages = "205007",
    year = "2025"
}

@misc{Leather:2026gnc,
    author = "Leather, Benjamin and others",
    title = "{Kerr metric perturbations for second-order self-force theory}",
    eprint = "2611.03888",
    archivePrefix = "arXiv",
    primaryClass = "gr-qc",
    month = "11",
    year = "2026"
}

@misc{Mei:2026oem,
    author = "Mei, Jianwei",
    title = "{Separating the linearized Einstein equations in Kerr}",
    eprint = "2607.16581",
    archivePrefix = "arXiv",
    primaryClass = "gr-qc",
    month = "7",
    year = "2026"
}

@article{Mei:2023pho,
    author = "Mei, Jianwei",
    title = "{Separating the linearized Einstein equations in the background of a Kerr black hole}",
    eprint = "2311.18409",
    archivePrefix = "arXiv",
    primaryClass = "gr-qc",
    doi = "10.1007/s11433-026-2975-2",
    journal = "Sci. China Phys. Mech. Astron.",
    volume = "69",
    number = "7",
    pages = "270415",
    year = "2026"
}

@article{Teukolsky:1972my,
    author = "Teukolsky, S. A.",
    title = "{Rotating black holes - separable wave equations for gravitational and electromagnetic perturbations}",
    reportNumber = "OAP-291",
    doi = "10.1103/PhysRevLett.29.1114",
    journal = "Phys. Rev. Lett.",
    volume = "29",
    pages = "1114--1118",
    year = "1972"
}

@article{Teukolsky:1973ha,
    author = "Teukolsky, Saul A.",
    title = "{Perturbations of a rotating black hole. I. Fundamental equations for gravitational electromagnetic and neutrino field perturbations}",
    doi = "10.1086/152444",
    journal = "Astrophys. J.",
    volume = "185",
    pages = "635--647",
    year = "1973"
}

@article{Teukolsky:1974yv,
    author = "Teukolsky, S. A. and Press, W. H.",
    title = "{Perturbations of a rotating black hole. III - Interaction of the hole with gravitational and electromagnetic radiation}",
    doi = "10.1086/153180",
    journal = "Astrophys. J.",
    volume = "193",
    pages = "443--461",
    year = "1974"
}

@article{Carter:1968ks,
    author = "Carter, B.",
    title = "{Hamilton-Jacobi and Schr{\"o}dinger separable solutions of Einstein's equations}",
    doi = "10.1007/BF03399503",
    journal = "Commun. Math. Phys.",
    volume = "10",
    number = "4",
    pages = "280--310",
    year = "1968"
}

@article{Carter:1968rr,
    author = "Carter, Brandon",
    title = "{Global structure of the Kerr family of gravitational fields}",
    doi = "10.1103/PhysRev.174.1559",
    journal = "Phys. Rev.",
    volume = "174",
    pages = "1559--1571",
    year = "1968"
}

@article{Walker:1970un,
    author = "Walker, M. and Penrose, R.",
    title = "{On quadratic first integrals of the geodesic equations for type \{22\} spacetimes}",
    doi = "10.1007/BF01649445",
    journal = "Commun. Math. Phys.",
    volume = "18",
    pages = "265--274",
    year = "1970"
}

@article{Kubiznak:2006kt,
    author = "Kubiz{\v{n}}{\'a}k, David and Frolov, Valeri P.",
    title = "{Hidden Symmetry of Higher Dimensional Kerr--NUT-AdS Spacetimes}",
    eprint = "gr-qc/0610144",
    archivePrefix = "arXiv",
    doi = "10.1088/0264-9381/24/3/F01",
    journal = "Class. Quant. Grav.",
    volume = "24",
    number = "3",
    pages = "F1--F6",
    year = "2007"
}

@article{Frolov:2017kze,
    author = "Frolov, Valeri P. and Krtou{\v{s}}, Pavel and Kubiz{\v{n}}{\'a}k, David",
    title = "{Black holes, hidden symmetries, and complete integrability}",
    eprint = "1705.05482",
    archivePrefix = "arXiv",
    primaryClass = "gr-qc",
    doi = "10.1007/s41114-017-0009-9",
    journal = "Living Rev. Rel.",
    volume = "20",
    number = "1",
    pages = "6",
    year = "2017"
}

@article{Chrzanowski:1975wv,
    author = "Chrzanowski, P. L.",
    title = "{Vector Potential and Metric Perturbations of a Rotating Black Hole}",
    doi = "10.1103/PhysRevD.11.2042",
    journal = "Phys. Rev. D",
    volume = "11",
    pages = "2042--2062",
    year = "1975"
}

@article{Kegeles:1979an,
    author = "Kegeles, L. S. and Cohen, J. M.",
    title = "{Constructive procedure for perturbations of spacetimes}",
    doi = "10.1103/PhysRevD.19.1641",
    journal = "Phys. Rev. D",
    volume = "19",
    pages = "1641--1664",
    year = "1979"
}

@article{Wald:1978vm,
    author = "Wald, Robert M.",
    title = "{Construction of Solutions of Gravitational, Electromagnetic, or Other Perturbation Equations from Solutions of Decoupled Equations}",
    doi = "10.1103/PhysRevLett.41.203",
    journal = "Phys. Rev. Lett.",
    volume = "41",
    pages = "203--206",
    year = "1978"
}

@article{Wald:1973wwa,
    author = "Wald, Robert M.",
    title = "{On perturbations of a Kerr black hole}",
    doi = "10.1063/1.1666203",
    journal = "J. Math. Phys.",
    volume = "14",
    number = "10",
    pages = "1453--1461",
    year = "1973"
}

@article{Green:2019nam,
    author = "Green, Stephen R. and Hollands, Stefan and Zimmerman, Peter",
    title = "{Teukolsky formalism for nonlinear Kerr perturbations}",
    eprint = "1908.09095",
    archivePrefix = "arXiv",
    primaryClass = "gr-qc",
    doi = "10.1088/1361-6382/ab7075",
    journal = "Class. Quant. Grav.",
    volume = "37",
    number = "7",
    pages = "075001",
    year = "2020"
}

@article{Toomani:2021jlo,
    author = "Toomani, Vahid and Zimmerman, Peter and Spiers, Andrew and Hollands, Stefan and Pound, Adam and Green, Stephen R.",
    title = "{New metric reconstruction scheme for gravitational self-force calculations}",
    eprint = "2108.04273",
    archivePrefix = "arXiv",
    primaryClass = "gr-qc",
    doi = "10.1088/1361-6382/ac37a5",
    journal = "Class. Quant. Grav.",
    volume = "39",
    number = "1",
    pages = "015019",
    year = "2022"
}

@article{Green:2022htq,
    author = "Green, Stephen R. and Hollands, Stefan and Sberna, Laura and Toomani, Vahid and Zimmerman, Peter",
    title = "{Conserved currents for a Kerr black hole and orthogonality of quasinormal modes}",
    eprint = "2210.15935",
    archivePrefix = "arXiv",
    primaryClass = "gr-qc",
    doi = "10.1103/PhysRevD.107.064030",
    journal = "Phys. Rev. D",
    volume = "107",
    number = "6",
    pages = "064030",
    year = "2023"
}

@misc{Hintz:2026jiw,
    author = "Hintz, Peter",
    title = "{Perturbations of Kerr--Newman black holes: separation and mode stability}",
    eprint = "2609.33661",
    archivePrefix = "arXiv",
    primaryClass = "gr-qc",
    month = "9",
    year = "2026"
}

@misc{Santos:2026pbu,
    author = "Santos, Jorge E.",
    title = "{Separation of gravitational perturbations of singly spinning Myers--Perry black holes}",
    eprint = "2610.18956",
    archivePrefix = "arXiv",
    primaryClass = "hep-th",
    month = "10",
    year = "2026"
}

@misc{Yoshida:2026yly,
    author = "Yoshida, Daisuke",
    title = "{Separation of variables for coupled radiative perturbations of Kerr--Newman-de Sitter black holes}",
    eprint = "2610.20500",
    archivePrefix = "arXiv",
    primaryClass = "gr-qc",
    month = "10",
    year = "2026"
}

@misc{Furugori:2026pjx,
    author = "Furugori, Hideo and Yoshida, Daisuke",
    title = "{A separation criterion for chiral systems and its application to Pleba{\'n}ski--Demia{\'n}ski perturbations}",
    eprint = "2611.21603",
    archivePrefix = "arXiv",
    primaryClass = "gr-qc",
    reportNumber = "TTI-MATHPHYS-46",
    month = "11",
    year = "2026"
}

@misc{Zhao:2026gen,
    author = "Zhao, Jun-Kun",
    title = "{Exact algebraic separation of the gravitoelectromagnetic perturbations of Kerr--Newman-(anti-)de Sitter black holes}",
    eprint = "2610.22274",
    archivePrefix = "arXiv",
    primaryClass = "gr-qc",
    month = "10",
    year = "2026"
}

@misc{Zhao:2026kcs,
    author = "Zhao, Jun-Kun and Lyu, Hong-Da",
    title = "{Separation of gravitational perturbations of Myers--Perry black holes}",
    eprint = "2611.21591",
    archivePrefix = "arXiv",
    primaryClass = "gr-qc",
    month = "11",
    year = "2026"
}

@article{Siemonsen:2019ebd,
    author = "Siemonsen, Nils and East, William E.",
    title = "{Gravitational wave signatures of ultralight vector bosons from black hole superradiance}",
    eprint = "1910.09476",
    archivePrefix = "arXiv",
    primaryClass = "gr-qc",
    doi = "10.1103/PhysRevD.101.024019",
    journal = "Phys. Rev. D",
    volume = "101",
    number = "2",
    pages = "024019",
    year = "2020"
}

@article{Baumann:2019eav,
    author = "Baumann, Daniel and Chia, Horng Sheng and Stout, John and ter Haar, Lotte",
    title = "{The Spectra of Gravitational Atoms}",
    eprint = "1908.10370",
    archivePrefix = "arXiv",
    primaryClass = "gr-qc",
    doi = "10.1088/1475-7516/2019/12/006",
    journal = "JCAP",
    volume = "12",
    pages = "006",
    year = "2019"
}

@article{Cannizzaro:2023jle,
    author = "Cannizzaro, Enrico and Sberna, Laura and Green, Stephen R. and Hollands, Stefan",
    title = "{Relativistic Perturbation Theory for Black-Hole Boson Clouds}",
    eprint = "2309.10021",
    archivePrefix = "arXiv",
    primaryClass = "gr-qc",
    doi = "10.1103/PhysRevLett.132.051401",
    journal = "Phys. Rev. Lett.",
    volume = "132",
    number = "5",
    pages = "051401",
    year = "2024"
}

@article{Brito:2020lup,
    author = "Brito, Richard and Grillo, Sara and Pani, Paolo",
    title = "{Black Hole Superradiant Instability from Ultralight Spin-2 Fields}",
    eprint = "2002.04055",
    archivePrefix = "arXiv",
    primaryClass = "gr-qc",
    doi = "10.1103/PhysRevLett.124.211101",
    journal = "Phys. Rev. Lett.",
    volume = "124",
    number = "21",
    pages = "211101",
    year = "2020"
}

@article{East:2023nsk,
    author = "East, William E. and Siemonsen, Nils",
    title = "{Instability and backreaction of massive spin-2 fields around black holes}",
    eprint = "2309.05096",
    archivePrefix = "arXiv",
    primaryClass = "gr-qc",
    doi = "10.1103/PhysRevD.108.124048",
    journal = "Phys. Rev. D",
    volume = "108",
    number = "12",
    pages = "124048",
    year = "2023"
}

@article{Marzola:2017lbt,
    author = "Marzola, Luca and Raidal, Martti and Urban, Federico R.",
    title = "{Oscillating Spin-2 Dark Matter}",
    eprint = "1708.04253",
    archivePrefix = "arXiv",
    primaryClass = "hep-ph",
    doi = "10.1103/PhysRevD.97.024010",
    journal = "Phys. Rev. D",
    volume = "97",
    number = "2",
    pages = "024010",
    year = "2018"
}

@article{Hassan:2011zd,
    author = "Hassan, S. F. and Rosen, Rachel A.",
    title = "{Bimetric Gravity from Ghost-free Massive Gravity}",
    eprint = "1109.3515",
    archivePrefix = "arXiv",
    primaryClass = "hep-th",
    doi = "10.1007/JHEP02(2012)126",
    journal = "JHEP",
    volume = "02",
    pages = "126",
    year = "2012"
}

@article{Barack:2018yvs,
    author = "Barack, Leor and Pound, Adam",
    title = "{Self-force and radiation reaction in general relativity}",
    eprint = "1805.10385",
    archivePrefix = "arXiv",
    primaryClass = "gr-qc",
    doi = "10.1088/1361-6633/aae552",
    journal = "Rept. Prog. Phys.",
    volume = "82",
    number = "1",
    pages = "016904",
    year = "2019"
}

@misc{Pound:2021qin,
    author = "Pound, Adam and Wardell, Barry",
    title = "{Black hole perturbation theory and gravitational self-force}",
    eprint = "2101.04592",
    archivePrefix = "arXiv",
    primaryClass = "gr-qc",
    doi = "10.1007/978-981-15-4702-7_38-1",
    month = "1",
    year = "2021"
}

@article{Pound:2019lzj,
    author = "Pound, Adam and Wardell, Barry and Warburton, Niels and Miller, Jeremy",
    title = "{Second-Order Self-Force Calculation of Gravitational Binding Energy in Compact Binaries}",
    eprint = "1908.07419",
    archivePrefix = "arXiv",
    primaryClass = "gr-qc",
    doi = "10.1103/PhysRevLett.124.021101",
    journal = "Phys. Rev. Lett.",
    volume = "124",
    number = "2",
    pages = "021101",
    year = "2020"
}

@article{Warburton:2021kwk,
    author = "Warburton, Niels and Pound, Adam and Wardell, Barry and Miller, Jeremy and Durkan, Leanne",
    title = "{Gravitational-Wave Energy Flux for Compact Binaries through Second Order in the Mass Ratio}",
    eprint = "2107.01298",
    archivePrefix = "arXiv",
    primaryClass = "gr-qc",
    doi = "10.1103/PhysRevLett.127.151102",
    journal = "Phys. Rev. Lett.",
    volume = "127",
    number = "15",
    pages = "151102",
    year = "2021"
}

@article{Pound:2013faa,
    author = "Pound, Adam and Merlin, Cesar and Barack, Leor",
    title = "{Gravitational self-force from radiation-gauge metric perturbations}",
    eprint = "1310.1513",
    archivePrefix = "arXiv",
    primaryClass = "gr-qc",
    doi = "10.1103/PhysRevD.89.024009",
    journal = "Phys. Rev. D",
    volume = "89",
    number = "2",
    pages = "024009",
    year = "2014"
}

@misc{LISA:2024hlh,
    author = "Colpi, Monica and others",
    collaboration = "LISA",
    title = "{LISA Definition Study Report}",
    eprint = "2402.07571",
    archivePrefix = "arXiv",
    primaryClass = "astro-ph.CO",
    month = "2",
    year = "2024"
}

@article{Cheung:2022rbm,
    author = "Cheung, Mark Ho-Yeuk and others",
    title = "{Nonlinear Effects in Black Hole Ringdown}",
    eprint = "2208.07374",
    archivePrefix = "arXiv",
    primaryClass = "gr-qc",
    doi = "10.1103/PhysRevLett.130.081401",
    journal = "Phys. Rev. Lett.",
    volume = "130",
    number = "8",
    pages = "081401",
    year = "2023"
}

@article{Mitman:2022qdl,
    author = "Mitman, Keefe and others",
    title = "{Nonlinearities in Black Hole Ringdowns}",
    eprint = "2208.07380",
    archivePrefix = "arXiv",
    primaryClass = "gr-qc",
    doi = "10.1103/PhysRevLett.130.081402",
    journal = "Phys. Rev. Lett.",
    volume = "130",
    number = "8",
    pages = "081402",
    year = "2023"
}

@article{Higuchi:1986py,
    author = "Higuchi, Atsushi",
    title = "{Forbidden Mass Range for Spin-2 Field Theory in De Sitter Space-time}",
    reportNumber = "YTP-86-06",
    doi = "10.1016/0550-3213(87)90691-2",
    journal = "Nucl. Phys. B",
    volume = "282",
    pages = "397--436",
    year = "1987"
}

@article{Deser:1983mm,
    author = "Deser, Stanley and Nepomechie, Rafael I.",
    title = "{Gauge Invariance Versus Masslessness in De Sitter Space}",
    reportNumber = "Print-83-0685 (BRANDEIS)",
    doi = "10.1016/0003-4916(84)90156-8",
    journal = "Annals Phys.",
    volume = "154",
    pages = "396",
    year = "1984"
}

@article{Deser:2001us,
    author = "Deser, Stanley and Waldron, A.",
    title = "{Partial masslessness of higher spins in (A)dS}",
    eprint = "hep-th/0103198",
    archivePrefix = "arXiv",
    reportNumber = "BRX-TH-486",
    doi = "10.1016/S0550-3213(01)00212-7",
    journal = "Nucl. Phys. B",
    volume = "607",
    pages = "577--604",
    year = "2001"
}

@misc{SM,
    note = "{See Supplemental Material at [URL will be inserted by publisher] for \textsc{Mathematica} notebooks that verify the identities, the Ans\"atze, the separated equations and the spectral curve stated in this Letter, and that reproduce the numerical values quoted}"
}

@article{Iyer:1994ys,
    author = "Iyer, Vivek and Wald, Robert M.",
    title = "{Some properties of Noether charge and a proposal for dynamical black hole entropy}",
    eprint = "gr-qc/9403028",
    archivePrefix = "arXiv",
    doi = "10.1103/PhysRevD.50.846",
    journal = "Phys. Rev. D",
    volume = "50",
    pages = "846--864",
    year = "1994"
}

@misc{BHPToolkit,
  title = {{Black Hole Perturbation Toolkit}},
  howpublished = {(\href{http://bhptoolkit.org/}{bhptoolkit.org})},
}

\onecolumngrid
\vspace{1.2em}
\begin{center}\textbf{\large End Matter}\end{center}
\vspace{0.3em}
\twocolumngrid
\appeq{A}

\textit{Appendix A: Tetrad calculus}---The nonvanishing products of the tetrad~\eqref{eq:tetrad} are $g_{\mu\nu}e_1{}^\mu e_2{}^\nu=-2\Sigma/\Delta_r$ and $g_{\mu\nu}e_3{}^\mu e_4{}^\nu=2\Sigma/\Delta_y$, so that a tensor is recovered from its components as $h_{\mu\nu}=\sum_{A,B}h_{AB}\,E^A{}_\mu E^B{}_\nu$ with the dual basis $E^1{}_\mu=-\Delta_re_{2\mu}/(2\Sigma)$, $E^2{}_\mu=-\Delta_re_{1\mu}/(2\Sigma)$, $E^3{}_\mu=\Delta_ye_{4\mu}/(2\Sigma)$, $E^4{}_\mu=\Delta_ye_{3\mu}/(2\Sigma)$. For a mode with components $V_A$, the numerator of Eq.~\eqref{eq:hab} contains $L_{AB}\equiv e_A{}^\mu e_B{}^\nu(V_{\mu;\nu}+V_{\nu;\mu})$, which is, with $A\in\{1,2\}$, $B\in\{3,4\}$ and $s_{AB}=x_A-x_B$ in the second line,
\begin{align}
L_{AA}&=2D_AV_A ,\label{eq:Laa}\\
L_{AB}&=s_{AB}^2\big[D_A\big(V_B/s_{AB}^2\big)+D_B\big(V_A/s_{AB}^2\big)\big],\label{eq:Lac}\\
L_{12}&=\frac{D_1(\Delta_rV_2)+D_2(\Delta_rV_1)}{\Delta_r}+\frac{2r(V_1-V_2)}{\Sigma}\nonumber\\
&\quad+\frac{2iy\Delta_y(V_3-V_4)}{\Sigma\Delta_r},\label{eq:L12}\\
L_{34}&=\frac{D_3(\Delta_yV_4)+D_4(\Delta_yV_3)}{\Delta_y}+\frac{2iy(V_3-V_4)}{\Sigma}\nonumber\\
&\quad+\frac{2r\Delta_r(V_1-V_2)}{\Sigma\Delta_y}.\label{eq:L34}
\end{align}
With Eqs.~\eqref{eq:Da},~\eqref{eq:Va}, and~\eqref{eq:hab} they give all components of $h_{\mu\nu}$ in terms of $\cR$, $\cS$ and their first derivatives, after Eq.~\eqref{eq:master} is used; for instance $h_{AA}=2D_AV_A/p_A$ and $h_{12}=L_{12}$. 
The component $h_{AA}$ is regular where $p_A=0$, because $D_AV_A$ vanishes there.

\appeq{B}
\textit{Appendix B: Symmetry operators and transversality}---The linearized Ricci tensor of an arbitrary symmetric $h_{\mu\nu}$ is $\delta R_{\mu\nu}[h_{\kappa\rho}]=\tfrac12(h^\kappa{}_{\mu;\nu\kappa}+h^\kappa{}_{\nu;\mu\kappa}-h_{\mu\nu;\kappa}{}^{\kappa}-h^\kappa{}_{\kappa;\mu\nu})$, and we define the field operator by
\begin{equation}\label{eq:fieldop}
\cE_{\mu\nu}{}^{\kappa\rho}h_{\kappa\rho}\equiv-2\,\delta R_{\mu\nu}[h_{\kappa\rho}]+(2\Lambda-\ms^2)h_{\mu\nu} .
\end{equation}
On transverse traceless fields it is the difference of the two sides of the first of Eqs.~\eqref{eq:FP}, and on a pure-gauge field it gives $\cE_{\mu\nu}{}^{\kappa\rho}(\zeta_{\kappa;\rho}+\zeta_{\rho;\kappa})=-\ms^2(\zeta_{\mu;\nu}+\zeta_{\nu;\mu})$. 
The algebraic map $h_{\mu\nu}\to H_{\mu\nu}\equiv k_{(\mu}{}^{\kappa}h_{\nu)\kappa}$ commutes with it up to a gauge transformation: for every transverse traceless $h_{\mu\nu}$,
\begin{equation}\label{eq:identity}
\cE_{\mu\nu}{}^{\kappa\rho}H_{\kappa\rho}=k_{(\mu}{}^{\sigma}\cE_{\nu)\sigma}{}^{\kappa\rho}h_{\kappa\rho}+U_{\mu;\nu}+U_{\nu;\mu},
\end{equation}
with the twisted divergence $U_\mu[h]$ {defined above Eq.~\eqref{eq:O1}}. 
The proof has three ingredients, each obtained by commuting covariant derivatives through $k_{\mu\nu}$ with Eq.~\eqref{eq:ccky} and, for the first, with its integrability condition [Eq.~(C.26) of Ref.~\cite{Frolov:2017kze}; square brackets denote antisymmetrization],
\begin{equation}\label{eq:intcon}
R_{\mu\nu\kappa[\rho}k^{\kappa}{}_{\sigma]}+g_{\nu[\rho}\xi_{\sigma];\mu}-g_{\mu[\rho}\xi_{\sigma];\nu}=0 .
\end{equation}
They are
\begin{align}
R_{\mu\kappa\nu\rho}H^{\kappa\rho}&=k_{(\mu}{}^{\sigma}R_{\nu)\kappa\sigma\rho}h^{\kappa\rho},\label{eq:ing1}\\
H_{\mu\nu;\kappa}{}^{\kappa}&=k_{(\mu}{}^{\sigma}h_{\nu)\sigma;\kappa}{}^{\kappa}+2\big(\xi^\kappa h_{\kappa(\mu}\big)_{;\nu)},\label{eq:ing2}\\
H_{\mu\nu}{}^{;\nu}&=\xi^\nu h_{\mu\nu}-U_\mu .\label{eq:ing3}
\end{align}
In $\delta R_{\mu\nu}[H_{\kappa\rho}]$, after derivatives are commuted with the help of $R_{\mu\nu}=\Lambda g_{\mu\nu}$, the gradients of $\xi^\kappa h_{\kappa\mu}$ from Eqs.~\eqref{eq:ing2} and~\eqref{eq:ing3} cancel and those of $U_\mu$ remain. 
On transverse traceless fields $\Oone_{\mu\nu}{}^{\kappa\rho}h_{\kappa\rho}=- \mathcal{L}_\xi h_{\mu\nu}+\cE_{\mu\nu}{}^{\kappa\rho}H_{\kappa\rho}+\ms^2H_{\mu\nu}$; on solutions this is $-\mathcal{L}_\xi h_{\mu\nu}+\ms^2H_{\mu\nu}+U_{\mu;\nu}+U_{\nu;\mu}$, whose tetrad components on a mode are Eq.~\eqref{eq:O1}. 
Here and below $\mathcal{L}_\xi$ is the Lie derivative along $\xi^\mu$.
Applying the field operator to the Ansatz~\eqref{eq:vector} and using Eq.~\eqref{eq:identity},
\begin{equation}\label{eq:twistE}
P_{(\mu}{}^{\sigma}\cE_{\nu)\sigma}{}^{\kappa\rho}h_{\kappa\rho}=-W_{\mu;\nu}-W_{\nu;\mu},
\end{equation}
with $W_\mu\equiv\ms^2V_\mu+i\beta\,U_\mu$. 
The twist on the left-hand side is invertible as in Eq.~\eqref{eq:hab}. Hence a transverse traceless $h_{\mu\nu}$ of the form~\eqref{eq:vector} with $W_\mu=0$ solves Eq.~\eqref{eq:FP}. 
Conversely, on a solution Eq.~\eqref{eq:twistE} states that $W_\mu$ is a Killing vector. 
For generic parameters the only Killing vectors of the metric~\eqref{eq:metric} are constant combinations of $\xi^\mu$ and $\eta^\mu$, whereas $W^\mu$, being built from $h_{\mu\nu}$, depends on $\tau$ and $\psi$ for modes with $(\omega,q)\neq(0,0)$; hence $W^\mu$ vanishes.

Equation~\eqref{eq:O2} was established by exact computer algebra~\cite{SM}. Written out,
\begin{align}
\fD_A={}&\frac{1}{\Delta_A^2}\frac{\partial}{\partial x_A}\Big(\Delta_A^3\frac{\partial}{\partial x_A}\Big)+8i\omega x_A+6\Xi\nonumber\\
&+\frac{\cK^2-2i\cK\Delta_A'}{\Delta_A}-(\ms^2+10\Lambda)x_A^2 ,\label{eq:frakDexp}
\end{align}
with $\cK=\cK(x_A)$ and $\Delta_A'\equiv\partial\Delta_A/\partial x_A$. For $\ms=0$ the equation $(\fD_A-\lambda)h_{AA}=0$ is the Teukolsky equation \cite{khanal1983rotating} at nonzero $\Lambda$ in the variable $x_A$
For Kerr, Teukolsky's separation constant~\cite{Teukolsky:1973ha} is $\lambda - s(s+1)$ with $s = 2$ for $h_{11}$ and $h_{33}$ and $s = -2$ for $\Delta_r^2h_{22}$ and $h_{44}$. 

Equation~\eqref{eq:trans} is the transversality condition along a principal direction. 
For a traceless mode let $s\equiv K^{\mu\nu}h_{\mu\nu}$ be the scalar in Eq.~\eqref{eq:Zdef}, and let $U'_\mu[h]=U_\mu[H[h]]$ be the twisted divergence of $H_{\mu\nu}$, i.e. formed as $U_\mu$ is from $h_{\mu\nu}$. 

It can be shown by algebraic manipulations \cite{SM} that
\begin{equation}\label{eq:kin}
C_A-\tfrac12D_As-2x_AU_A+4U'_A=c_A\,e_A{}^\mu h_{\mu\nu}{}^{;\nu} ,
\end{equation}
with $c_1=c_2=y^2$ and $c_3=c_4=-r^2$, so that the left-hand side vanishes for a transverse field.

Next, we need an explicit form for $U'_A$. 
By Eq.~\eqref{eq:vector}, $i\beta H_{\mu\nu}=V_{\mu;\nu}+V_{\nu;\mu}-h_{\mu\nu}$.
Thus we can relate $U'_A$ to $U_A$ by finding an expression for the twisted divergence of a pure gauge field. 
Using Eq.~\eqref{eq:ccky} and $R_{\mu\nu}=\Lambda g_{\mu\nu}$, we have  $U_\mu[2X_{(\nu;\rho)}]=-\tfrac32\mathcal{L}_\xi X_{\mu}-\tfrac12\phi_{,\mu}-\Lambda k_\mu{}^\nu X_\nu$ with $\phi\equiv\xi^\mu X_\mu+k^{\mu\nu}X_{\nu;\mu}$.

With $i\beta\,U_\mu=-\ms^2V_\mu$ and $\mathcal{L}_\xi V_{\mu}=-i\omega V_\mu$, Eq.~\eqref{eq:kin} becomes Eq.~\eqref{eq:trans} with $Z$ of Eq.~\eqref{eq:Zdef}. 
Both identities hold for arbitrary traceless $h_{\mu\nu}$ and arbitrary $X_\mu$ and were verified by computer algebra~\cite{SM}.

In the main text, the first of Eqs.~\eqref{eq:pair} is the tetrad-diagonal component of Eq.~\eqref{eq:vector}, and Eq.~\eqref{eq:hess} that of the covariant form of the eigenequation for $\mathcal{O}_2$~\eqref{eq:joint}.
Explicitly, for eigenmodes of the field equations~\eqref{eq:FP} and $\mathcal{O}_1$, with $\lambda$ as in Eq.~\eqref{eq:Q}, this reads~\cite{SM}
\begin{multline}\label{eq:double}
\beta^2(\mathcal{O}_2-\lambda)h_{\mu\nu}=-(3m^2-2\Lambda)\Big [
P_\mu{}^\kappa P_\nu{}^\rho h_{\kappa\rho}
\\
+\tfrac12\beta^2g_{\mu\nu}K^{\kappa\rho}h_{\kappa\rho}-\varepsilon\,h_{\mu\nu}-Y_{\mu;\nu}-Y_{\nu;\mu}+\ms^2Z\,g_{\mu\nu}\Big] ,
\end{multline}
with $Y_\mu=2P_\mu{}^\kappa V_\kappa-Z_{,\mu}$.
Thus square brackets vanish for eigenmodes 
and if $3m^2=2\Lambda$ we simply impose it.
Since $\mathcal{O}_2$ maps traceless fields to traceless fields, its trace has actually been fixed by the field equations~\eqref{eq:FP}, and is an additional constraint $Z$ must satisfy.
From it one recovers Eq.~\eqref{eq:wave}, using Eq.~\eqref{eq:Zdef}, $V^\mu{}_{;\mu}=0$, and $k^{\mu\nu}{}_{;\mu}=3\xi^\nu$.

The scalar ansatz Eq.~\eqref{eq:scalar} can be recovered by working directly with the terms in the square bracket.
For any vector $X_\mu$, let $L_{\mu\nu}[X_\sigma]\equiv X_{\mu;\nu}+X_{\nu;\mu}$, $\hat X_\mu\equiv P_\mu{}^\nu X_\nu$, $\check X_\mu\equiv P_\mu{}^\nu\hat X_\nu$, and let $\simeq$ denote equality up to a multiple of $g_{\mu\nu}$. 
For any $X_\mu$ and scalar $\Psi$, Eq.~\eqref{eq:ccky} and the Killing equation for $\xi^\mu$ imply
\begin{align}
P_\mu{}^\kappa P_\nu{}^\rho L_{\kappa\rho}[X_\sigma]&\simeq2P_{(\mu}{}^{\kappa}L_{\nu)\kappa}[\hat X_\sigma]-L_{\mu\nu}[\check X_\sigma],\label{eq:idG}\\
P_{(\mu}{}^{\kappa}L_{\nu)\kappa}[\Psi_{,\sigma}]&\simeq L_{\mu\nu}\big[P_\sigma{}^\kappa \Psi_{,\kappa}+i\beta \Psi\xi_\sigma\big] .\label{eq:idH}
\end{align}
Twisting {the square bracket terms in} Eq.~\eqref{eq:double} on one index and using Eq.~\eqref{eq:vector}, we obtain $L_{\mu\nu}[\check V_\sigma+\varepsilon V_\sigma-P_\sigma{}^\kappa Z_{,\kappa}-i\beta Z\xi_\sigma]\simeq0$. 
The vector whose components are the brackets in Eq.~\eqref{eq:first} is therefore a conformal Killing vector, for type D a Killing vector~\cite{SM}, and vanishes like $W_\mu$. This is again the scalar ansatz reduction of $V$ in Eq.~\eqref{eq:scalar}.

\appeq{C}
\textit{Appendix C: Separation of master equation and its singularities}---The relations between the separation constants follow from the compatibility of Eqs.~\eqref{eq:master} and~\eqref{eq:second}. With $\mathfrak{M}f$, $\mathfrak{N}f$, and $\chi$ as defined below Eq.~\eqref{eq:second}, a direct computation gives
\begin{equation}\label{eq:compat}
(\mathfrak{M}-\kappa)f-\chi\,(\mathfrak{N}-\gamma)f=\frac{c_0+c_2x^2+c_4x^4}{(p_+^2+\varepsilon)(p_-^2+\varepsilon)}\,f ,
\end{equation}
with $c_4=\beta^2[2(2\omega\beta-\ms^2)-\beta^2\kappa]$, $c_2=\beta^2[\gamma+2(\varepsilon-1)\kappa+4\Xi]-4\omega\beta(1+2\varepsilon)+2(1+\varepsilon)(2\Lambda-\ms^2)$, and $c_0=(1+\varepsilon)[\gamma-(1+\varepsilon)\kappa]+4\beta[(2+\varepsilon)q-a^2\beta]$.
The conditions $c_4=0$ and $c_2=0$ are Eqs.~\eqref{eq:consts} and~\eqref{eq:Q}, and $c_0=0$ is then Eq.~\eqref{eq:curve}; $\cM$ does not appear. 
These values of the separation constants are then sufficient for transversality and for $i\beta\,U_\mu+\ms^2V_\mu=0$.

We analyzed the singularities of Eqs.~\eqref{eq:master} and~\eqref{eq:second} by the Frobenius method (see explicit computation in Supplemental Material \cite{SM}). Apart from $x=\infty$, Eq.~\eqref{eq:master} has three sets of singular points, all regular.
The roots of $\Delta$ are singular points with the same exponents as for the scalar wave equation.
The four zeros of $(p_+^2+\varepsilon)(p_-^2+\varepsilon)$ are apparent singularities with no logarithms, and $V_A$ of Eq.~\eqref{eq:Va} remains finite there. 
This structure is shared by Eq.~\eqref{eq:second}. 
However, on top of that, the leading coefficient of Eq.~\eqref{eq:master} vanishes at the two zeros of $p_+p_-+\varepsilon$. 
These points are apparent singularities free of logarithms if and only if the spectral curve in Eq.~\eqref{eq:curve} holds.
For Eq.~\eqref{eq:second}, these points are ordinary (nonsingular) points.

\appeq{D}
\textit{Appendix D: Nonrotating limit}---For Kerr-(A)dS the exponents $\pm i\cK/(\dd\Delta/\dd x)$ of Eq.~\eqref{eq:master} at the axis $y=\pm a$ are $\pm\hat m/2$, with the azimuthal number $\hat m=(q+a^2\omega)/[a(1+\tfrac13\Lambda a^2)]$, which is $q/a+a\omega$ for Kerr.
Let $a\to0$ at fixed $\beta$ and $\hat m$, with $y=a\cos\theta$.
Then $q=a\hat m+O(a^2)$, $\Xi\to1$, and the curve~\eqref{eq:curve} factorizes into $\varepsilon+1$ times a factor linear in $\varepsilon$.
On the branch with finite $\varepsilon$ the weights of the angular equation~\eqref{eq:master} become constant, and its regular solutions are the spherical harmonics of degree $\ell$, which requires $(\ms^2-2\omega\beta)(1+\varepsilon)=\ell(\ell+1)\,\beta^2$.
Together with the curve this gives the cubic
\begin{align}\label{eq:even}
(\ms^2-2\omega\beta)&(3\omega\beta-\beta^2-2\ms^2)\nonumber\\
&=\ell(\ell+1)\,\beta^2\,(\omega\beta+\Lambda-2\ms^2) .
\end{align}

On the branch $\varepsilon\to-1$ the curve at order $a$ reads $(1+\varepsilon)(\beta^2-3\omega\beta+2\ms^2)=a\hat m\beta^3$. For $\hat m\neq0$ it gives $1+\varepsilon=O(a)$, and the angular equation at leading order depends on $\beta$ and $\varepsilon$ only through $(1+\varepsilon)/(a\beta)$. An invertible first-order differential operator maps the solutions of the associated Legendre equation onto those of this equation and preserves regularity at the poles in both directions~\cite{SM}. Regular solutions therefore exist if and only if $1+\varepsilon=2a\hat m\beta/[\ell(\ell+1)]$ with an integer $\ell\geq|\hat m|$, and the curve becomes
\begin{equation}\label{eq:odd}
(\ell-1)(\ell+2)\,\beta^2+6\omega\beta-4\ms^2=0 .
\end{equation}

\begin{table}[t]
\caption{\label{tab:modes}Angular eigenvalues $\beta$, in units of $1/M$, and the corresponding $\varepsilon$ for Kerr with $\Lambda=N=0$, multipole $\ell=2$, azimuthal number $1$, $M\omega=2/5$, and $M^2\ms^2=1/10$. The first column follows from Eqs.~\eqref{eq:even} (even) and~\eqref{eq:odd} (odd). For values in Kerr-(A)dS see the Supplemental Material~\cite{SM}.}
\begin{ruledtabular}
\begin{tabular}{lddd}
 & \multicolumn{1}{c}{$\beta$, $a\to0$} & \multicolumn{1}{c}{$\beta$, $a=M/2$} & \multicolumn{1}{c}{$\varepsilon$, $a=M/2$}\\
\colrule
even & 0.07095 & 0.07194 & -0.30798\\
even & -0.41154 & -0.46608 & 1.68230\\
even & 0.42809 & 0.40566 & -4.80812\\
odd & 0.13589 & 0.13635 & -0.98193\\
odd & -0.73589 & -0.87711 & -1.17498\\
\end{tabular}
\end{ruledtabular}
\end{table}

For $\hat m=0$ and $\beta^2-3\omega\beta+2\ms^2\neq0$ one has instead $1+\varepsilon=O(a^2)$, and the same map at order $a^0$ gives $2(\beta^2-3\omega\beta+2\ms^2)=\ell(\ell+1)\,\beta^2$ with $\ell\geq1$~\cite{SM}, which is again Eq.~\eqref{eq:odd}. The cosmological constant drops out in both cases.
Equation~\eqref{eq:even} loses one root at $\ell=1$, where the coefficient of $\beta^3$ vanishes, and at $\ell=0$ its only admissible root is $\beta=\ms^2/(2\omega)$, the other two having $\varepsilon=-1$; Eq.~\eqref{eq:odd} has one root at $\ell=1$. 
For $\ms\to0$ and $\Lambda=0$ one root of each of Eqs.~\eqref{eq:even} and~\eqref{eq:odd} tends to $\beta=-6\omega/[(\ell-1)(\ell+2)]$, which is Eq.~\eqref{eq:massless}, and the other three vanish as $\ms^2$. Table~\ref{tab:modes} follows the five eigenvalues of $\ell=2$ to a rotating black hole.

\end{document}